\documentclass[reprint,superscriptaddress,aps,prb,twocolumn,floatfix]{revtex4-2}
\usepackage[utf8]{inputenc}
\usepackage{textcomp} 
\usepackage{setspace}
\usepackage{amsmath}
\usepackage{breqn}
\usepackage{graphicx}
\usepackage{verbatim}
\usepackage{float}
\usepackage{ulem}

\usepackage{amsfonts}
\usepackage{amssymb}
\usepackage{xcolor}
\usepackage{soul}
\usepackage{tabularx}
\usepackage{array}
\setcitestyle{super}
\usepackage[colorlinks,linkcolor=blue,anchorcolor=blue,citecolor=blue,urlcolor=black]{hyperref}
\DeclareGraphicsExtensions{.pdf,.eps,.png,.jpg,.mps}
\usepackage{booktabs}
\usepackage{makecell}
\usepackage{threeparttable}
\usepackage{multirow}
\usepackage{ragged2e} 
\usepackage{booktabs}     
\usepackage{multirow}     
\usepackage{adjustbox}    
\usepackage{rotating}
\usepackage{chngcntr}
\usepackage{bm}

\begin{document}

\title{Photonic Computing for General Tasks}
\author{Zhengyu Wang$^{1,\dagger}$, Zuoqi Zhong$^{1,\dagger}$, Ziqi Huang$^{1,\dagger}$, Qingyao Liang$^{1}$, Shiyue Hua$^{2}$, Shanshan Yu$^{2}$, Chun Yang$^{2}$,  Xiangpeng Zhang$^{1}$, Yujun Chen$^{1}$, Jiahui Huang$^{1}$, Hao He$^{1}$, Yang Huang$^{2}$, Jinghui Zou$^{2}$, Feng Wang$^{2}$, Huaiyu Meng$^{2,*}$, Yichen Shen$^{2,*}$ and Lin Chang$^{1,3,*}$\\
\vspace{3pt}
$^1$State Key Laboratory of Photonics and Communications, School of Electronics, Peking University, Beijing, 100871, China.\\
$^2$Xizhi Technology Co., Ltd, Shanghai, China.\\
$^3$Frontiers Science Center for Nano-optoelectronics, Peking University, Beijing, 100871, China.\\
$^\dagger$These authors contributed equally to this work.\\
\vspace{3pt}
Corresponding authors: $^*$huaiyu@xztech.ai, $^*$yichen@xztech.ai, $^*$linchang@pku.edu.cn.}


\date{\today}

\maketitle


\noindent\textbf{Abstract} \\
\textbf{Photonic computing systems have attracted considerable interest due to their potential for high-speed, large-bandwidth, and energy-efficient operations. However, their application to complex tasks---such as large language models (LLMs), computer vision (CV), and signal processing---remains challenging, as these often require both high precision and large scale. Previous attempts to address these requirements have introduced substantial hardware overhead and are difficult to match the performance of modern electronic systems. Here, we present a general-purpose hardware-software co-designed photonic computing architecture that overcomes these barriers through a photonic-aware quantization and distribution algorithm, with a full-stack, graphics processing unit (GPU)-like opto-electronic compute card.
With this architecture, we achieve general-purpose and robust computation on real-world photonic hardware with minimal electronic overhead.
To the best of our knowledge, we achieve, for the first time, photonic implementations of billion-parameter LLMs, state-of-the-art CV tasks, and large-scale fast Fourier transform (FFT) for signal processing. These results represent up to a 3-orders-of-magnitude increase in model scale over previous photonic systems. We demonstrate the first parallel photonic computing cluster based on multiple compute cards, achieving scale-up photonic computing. Notably, our system sustains long-term stable operation for at least 30 days.
Overall, our method establishes a generalizable and robust architecture that gives photonic computing GPU-like generality and usability, bridging the substantial gap between photonic and electronic computing for general-purpose tasks.}

\begin{figure*}[ht]
\centering
\includegraphics[width = 18cm]{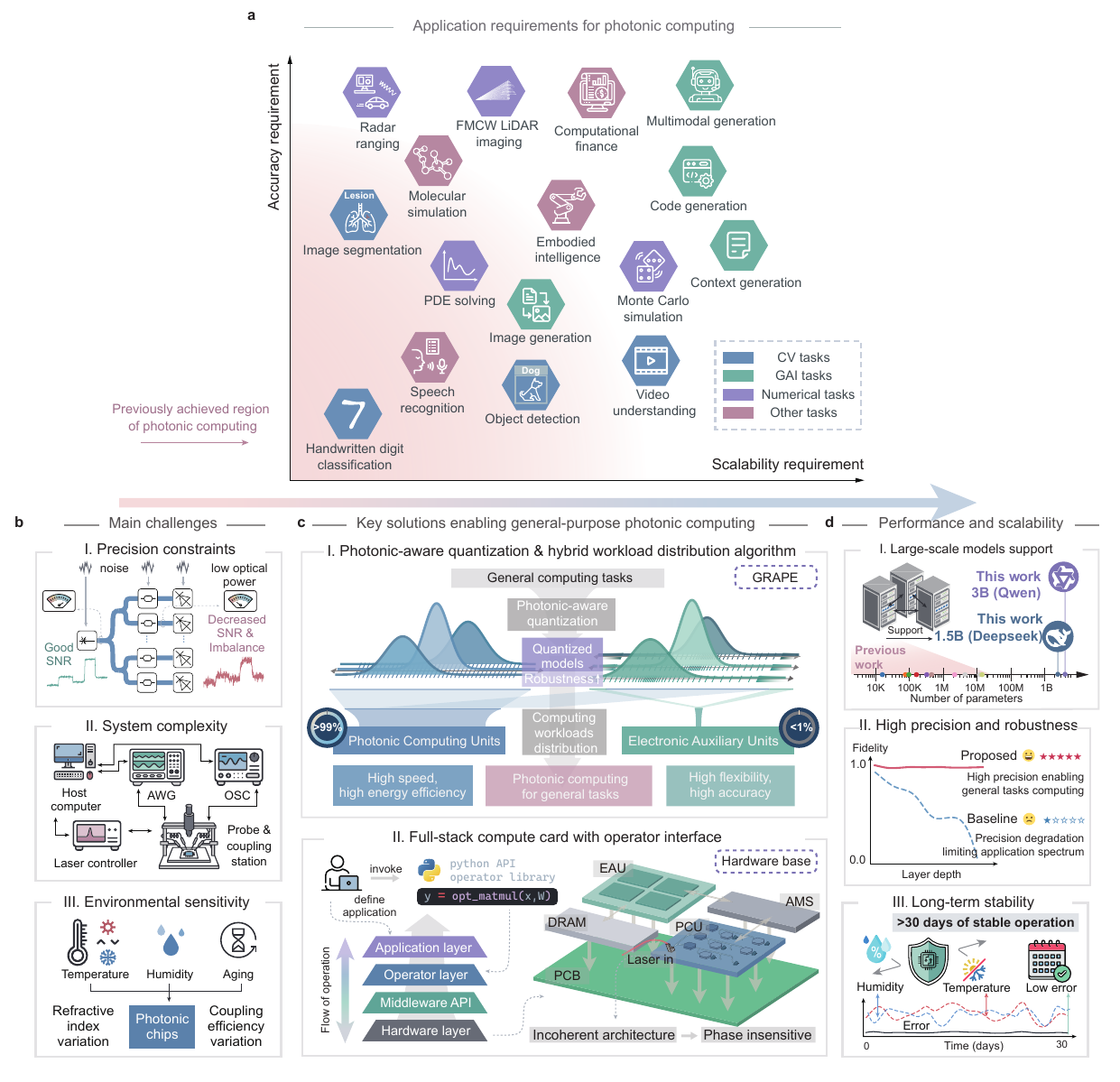}
\caption{\textbf{Architecture and implementation of GRAPE for robust and scalable general-purpose photonic computing.} 
\textbf{a,} Application requirements for photonic computing, shown qualitatively in terms of scalability and accuracy. Representative tasks are grouped into CV, GAI, numerical computation and other applications. Previously demonstrated photonic systems were largely restricted to the lower-left region owing to limited scale and accuracy. 
\textbf{b,} Major challenges for practical photonic computing, including limited precision, system complexity, and sensitivity to environmental perturbations. 
\textbf{c,} GRAPE algorithm co-design with hardware base. 
Top, GRAPE employs a unified algorithm consisting of photonic-aware quantization and hybrid workload distribution to enable efficient and accurate execution of workloads on hybrid opto-electronic hardware with minimal electronic assistance.
Bottom, the hardware base of GRAPE, is a full-stack hybrid opto-electronic compute card featuring an easy-to-access operator interface and PCB-level integration of the PCU, EAU, memory, and mixed-signal modules. 
\textbf{d,} Performance characteristics of GRAPE, including scalability to large models and clustered systems, high precision and robustness, and stable long-term operation.} 

\label{fig1}
\end{figure*}

\vspace{3pt}
\noindent
\textbf{Introduction} \\
\noindent Recent progress in artificial intelligence (AI) has created an unprecedentedly growing demand for computational capacity\cite{lecunDeepLearning2015, caoComprehensiveSurveyAIGenerated2023, liLargeLanguageModel2025}. This demand is dominated by large-scale linear operations, particularly matrix multiplications\cite{vaswaniAttentionAllYou2017, jaredkaplanScalingLawsNeural2020}, which constitute the bulk of computation across diverse domains. As illustrated in Fig. \ref{fig1}a, these applications span from CV and generative AI (GAI) to numerical computing. As Moore's law slows down and traditional electronic systems approach their physical limits, there is an urgent need to explore alternative computing paradigms\cite{mehonicRoadmapNeuromorphicComputing2024}. Among these, photonic computing stands out due to its potential for ultra-high speed\cite{huaIntegratedLargescalePhotonic2025,xu11TOPSPhotonic2021,zhouLargescaleNeuromorphicOptoelectronic2021,lin120GOPSPhotonic2024,bandyopadhyaySinglechipPhotonicDeep2024}, massive parallelism\cite{baiMicrocombbasedIntegratedPhotonic2023,ouHypermultiplexedIntegratedPhotonics2025,bruckerhoff-pluckelmannProbabilisticPhotonicComputing2024}, and superior energy efficiency\cite{shenDeepLearningCoherent2017,zhuSpaceefficientOpticalComputing2022,chenDeepLearningCoherent2023,xuLargescalePhotonicChiplet2024,zhangUnlockingHighSpeedEnergyEfficiency2025}, making it uniquely suited to accelerate crucial linear operations\cite{mcmahonPhysicsOpticalComputing2023,zhouPhotonicMatrixMultiplication2022,zhuIntelligentComputingLatest2023,farmakidisIntegratedPhotonicNeuromorphic2024} in these applications.

Although numerous recent studies in photonic computing have demonstrated impressive performance in specific tasks, with notable gains in throughput and energy efficiency, they still fall short of a GPU-like general-purpose computing platform. Many existing demonstrations are still task-specific\cite{liaoHeterointegratedPerovskiteSi3N42025,chenOpticalGenerativeModels2025,zhuSpaceefficientOpticalComputing2022}, making them difficult to program and extend to diverse workloads in the way that CPUs and GPUs enable general-purpose computation. Reconfigurable photonic computing systems have broadened the range of accessible tasks\cite{xu11TOPSPhotonic2021,lin120GOPSPhotonic2024,baiMicrocombbasedIntegratedPhotonic2023,maxwellgandersonOpticalTransformers2024,ahmedUniversalPhotonicArtificial2025,huaIntegratedLargescalePhotonic2025}, but broader deployment remains constrained by limitations in precision, integration and packaging, and environmental robustness, as summarized in Fig. 1b. As a result, current photonic computing systems remain difficult to scale to large problem sizes and computationally complex tasks, with practical demonstrations to date largely remaining at the million-parameter scale.


To this end, we present a general-purpose photonic computing system by building GRAPE (General-purpose Robust Architecture for Photonic Execution), a photonic computing architecture that enables scalable computation across a wide range of tasks. At the core of GRAPE is a hybrid opto-electronic quantization and distribution algorithm deployed on full-stack, highly robust opto-electronic compute cards.
In our algorithm, we employ a photonic-aware quantization scheme that explicitly accounts for the noise characteristics of photonic computing, with hybrid workload distribution between photonic and electronic computing. By maintaining an extremely high photonic computing ratio (up to 99\%), while introducing only a minimal amount of necessary electronic computation, the algorithm ensures strong performance and high efficiency across a wide range of workloads. On the full-stack opto-electronic card, we accomplish a unified architecture spanning from the hardware layer to the application layer, mapping diverse workloads onto calibrated photonic-electronic execution through diverse pre-defined linear operators.

GRAPE unlocks unprecedented computational capability for photonics: for the first time, we successfully deploy billion-parameter LLMs on a hybrid opto-electronic computing system, a photonic computing cluster across multiple opto-electronic compute cards; 
we also execute state-of-the-art CV tasks and process large-scale FFT, all achieving accuracies comparable to 32-bit (FP32) computations on conventional CPUs and GPUs (Extended Data Table \ref{tab:comparison_photonic} and \ref{grape}). GRAPE achieves this robust and practical performance on a physically implemented platform of considerably small matrix-vector multiplication (MVM) size, without relying on costly hardware-level corrections, while maintaining minimal cost. These findings position GRAPE as a general-purpose and robust architecture to empower a standard photonic computing platform, bridging the substantial gap between photonic computing and electronic computing for general-purpose tasks. 

\begin{figure*}[ht]
\centering
\includegraphics[width = 18cm]{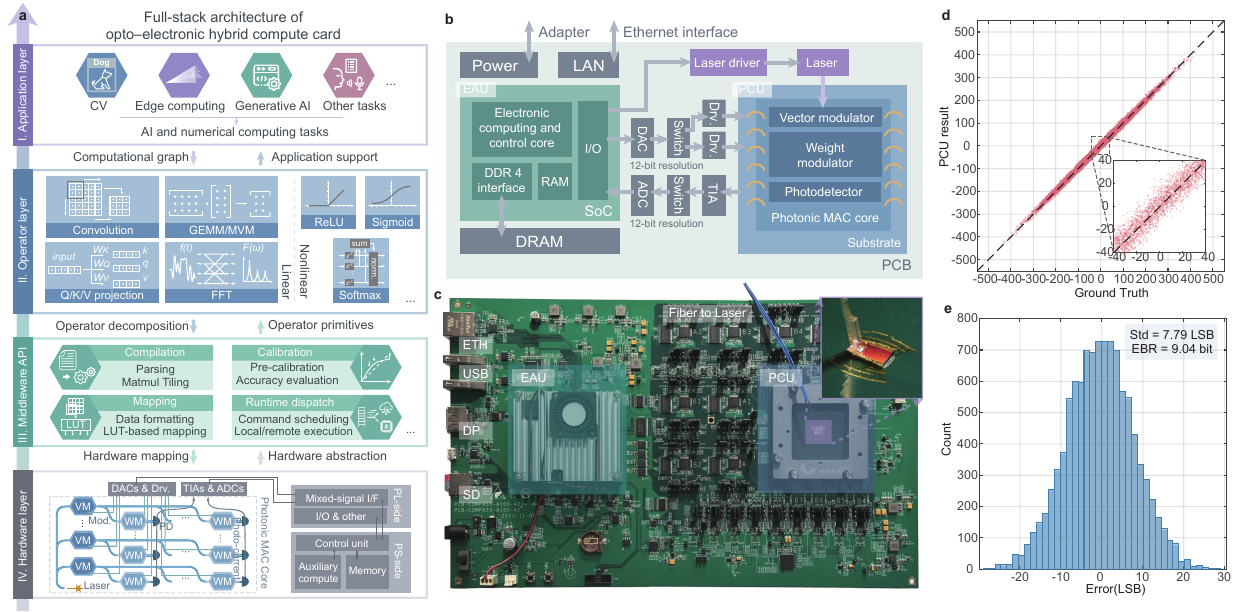}
\caption{\textbf{Full-stack compute card and precision characterization of the hybrid opto-electronic hardware base.}
\textbf{a,} Full-stack organization of the compute card for end-to-end hybrid opto-electronic computing. The card spans the application, operator, middleware API, and hardware layers. Application workloads are represented as computational graphs, decomposed into operators, and mapped onto the underlying hardware through compilation, lookup table (LUT)-based mapping, calibration, and runtime dispatch. GEMM, general matrix--matrix multiplication; Q/K/V, query/key/value; VM, vector modulator; WM, weight modulator; PD, photodetector.
\textbf{b,} Board-level diagram of the hardware. The card integrates the PCU, EAU, on-board memory, mixed-signal interface circuits, and power, laser, and Ethernet interfaces on a single printed circuit board. SoC, system on chip; Drv., driver.
\textbf{c,} Photograph of the compute card. Blue and green overlays indicate the PCU and the EAU, respectively; the inset shows the packaged photonic chip.
\textbf{d,e,} Precision characterization of the PCU based on 10,000 random dot products with inputs uniformly sampled over the 8-bit range. \textbf{d,} Correlation between measured PCU outputs \(\hat{y}\) and ground-truth \(y\). \textbf{e,} Distribution of the error \(y-\hat{y}\), which is approximately Gaussian, with a standard deviation of 7.79 least significant bits (LSB) and an effective bit resolution (EBR) of 9.04.}
\label{fig2}

\label{fig2}
\end{figure*}

\vspace{3pt}
\noindent
\noindent\textbf{GRAPE and its hardware base}



\noindent\textbf{Architecture of GRAPE:} 
GRAPE defines an architecture for efficiently deploying full-precision AI and numerical workloads onto hybrid photonic--electronic hardware. As shown in Fig. \ref{fig1}c, the core of GRAPE is a unified algorithm consisting of photonic-aware quantization (PAQ) and hybrid workload distribution.

Across different workloads, this algorithm is instantiated differently depending on training accessibility. When model retraining is feasible, PAQ is implemented through retraining with hardware-in-the-loop noise modeling, producing weights that are intrinsically robust to hardware noise. In this regime, all linear computations can be safely executed on the photonic computing unit (PCU), while the electronic auxiliary unit (EAU) is primarily responsible for control, scheduling, and result aggregation, without directly participating in linear computation.

In contrast, when retraining is not feasible, such as for large-scale pretrained models, PAQ is realized through post-training quantization. In addition to control and data orchestration, the EAU selectively handles a small fraction of linear computations (typically around 1\%) in full precision for activation outliers, while the PCU executes the bulk of linear operations (up to 99\%) in the low-bit integer (INT) domain. This division of labor enables high throughput and energy efficiency while maintaining accuracy, by reserving limited electronic computation for components that are most sensitive to quantization and hardware noise.

This combination of PAQ and workload partitioning is broadly applicable to linear operations, which constitute the dominant portion of computation in modern deep learning workloads, thereby enabling high throughput and energy efficiency with only minimal electronic assistance. More detailed discussions of the algorithm and execution schemes are provided in the Methods and Supplementary Information.

\noindent\textbf{Hardware base:}
The hardware base of GRAPE is an opto-electronic compute card named Gazelle \cite{gazelle} that operates across the application, operator, middleware, and hardware layers, as shown in Fig. \ref{fig2}a. This card serves as the physical base for validating the proposed architecture and execution algorithm.
The application layer hosts diverse AI and numerical computing tasks. Central to this stack is the operator layer, which exposes a set of operator primitives that encapsulate the capabilities of the compute card and provide a convenient interface for upper-layer workload invocation and processing. The middleware layer supports these operators through compilation, lookup table (LUT)-based mapping, calibration, and runtime dispatch, thereby bridging algorithm-level abstractions and low-level hardware execution.

The compute card integrates a PCU, an EAU, an on-board memory, and mixed-signal interface circuits on a single printed circuit board (PCB), as shown in Fig. \ref{fig2}b. The PCU is realized as a custom photonic integrated circuit (PIC) and functions as the optical multiply-accumulate (MAC) engine.
The EAU is built around a system-on-chip (SoC) field-programmable gate array (FPGA) with ARM cores and works together with local random access memory (RAM), a DDR4 interface, and off-chip dynamic random access memory (DRAM) to support control, scheduling, data movement, and auxiliary electronic processing. Mixed-signal modules, including digital-to-analog converters (DACs), drivers, transimpedance amplifiers (TIAs), and analog-to-digital converters (ADCs), bridge the electronic and photonic domains by supporting signal generation, modulation driving, photocurrent readout, and digitization. The EAU also controls the input laser of the PCU, while the Ethernet/LAN interface supports external coordination and multi-card interconnection.
A photograph of the compute card is shown in Fig. \ref{fig2}c, where the PCU and the EAU are highlighted.

To ensure reliable execution, the compute card undergoes a pre-calibration procedure to characterize device responses and generate the calibration data used by the middleware. After power-on calibration, the card can sustain high-precision and stable operation over extended periods, even under continuously varying environmental conditions.
During execution, upper-layer workloads are expressed in terms of the supported operators exposed by the operator layer. The middleware then performs compilation, hardware mapping, calibration-aware configuration, and runtime dispatch, translating these operators into hardware-executable instruction flows.
For linear operations such as matrix multiplication, convolution, and Fourier transform, hardware mapping uses a pre-characterized LUT to convert input values into calibrated control voltages.
These signals are generated by the SoC FPGA and delivered to the PCU through high-speed DACs and drivers, where vector modulators and weight modulators encode the inputs and weights onto the optical path. The resulting optical signals are detected by photodetectors (PDs), and the aggregated photocurrent is digitized by TIAs and high-speed ADCs. The digitized partial sums are then returned to the SoC FPGA for post-processing and accumulation. In addition to system control and data movement, the EAU also provides auxiliary electronic computing capability. Together, these capabilities establish the hardware base for programmable hybrid photonic--electronic execution and support a broad class of operators, particularly linear operations central to AI and numerical computing.

To characterize the computational precision of the PCU, we evaluated 10,000 random dot products with input values uniformly sampled over the 8-bit integer range. As shown in Fig. \ref{fig2}d, the measured PCU outputs (\(\hat{y}\)) closely match the ground-truth values (\(y\)). The error distribution in Fig. \ref{fig2}e is approximately Gaussian, with a standard deviation of 7.79 LSB and an EBR of 9.04. The calibrated PCU also maintains stable computational precision over a broad range of incident optical powers, including the low-power regime where noise becomes increasingly significant (Extended Data Fig. \ref{extended_fig3}). A more detailed discussion of precision is provided in Supplementary Note \uppercase\expandafter{\romannumeral1}.

\begin{figure*}[ht]
\centering
\includegraphics[width = 18cm]{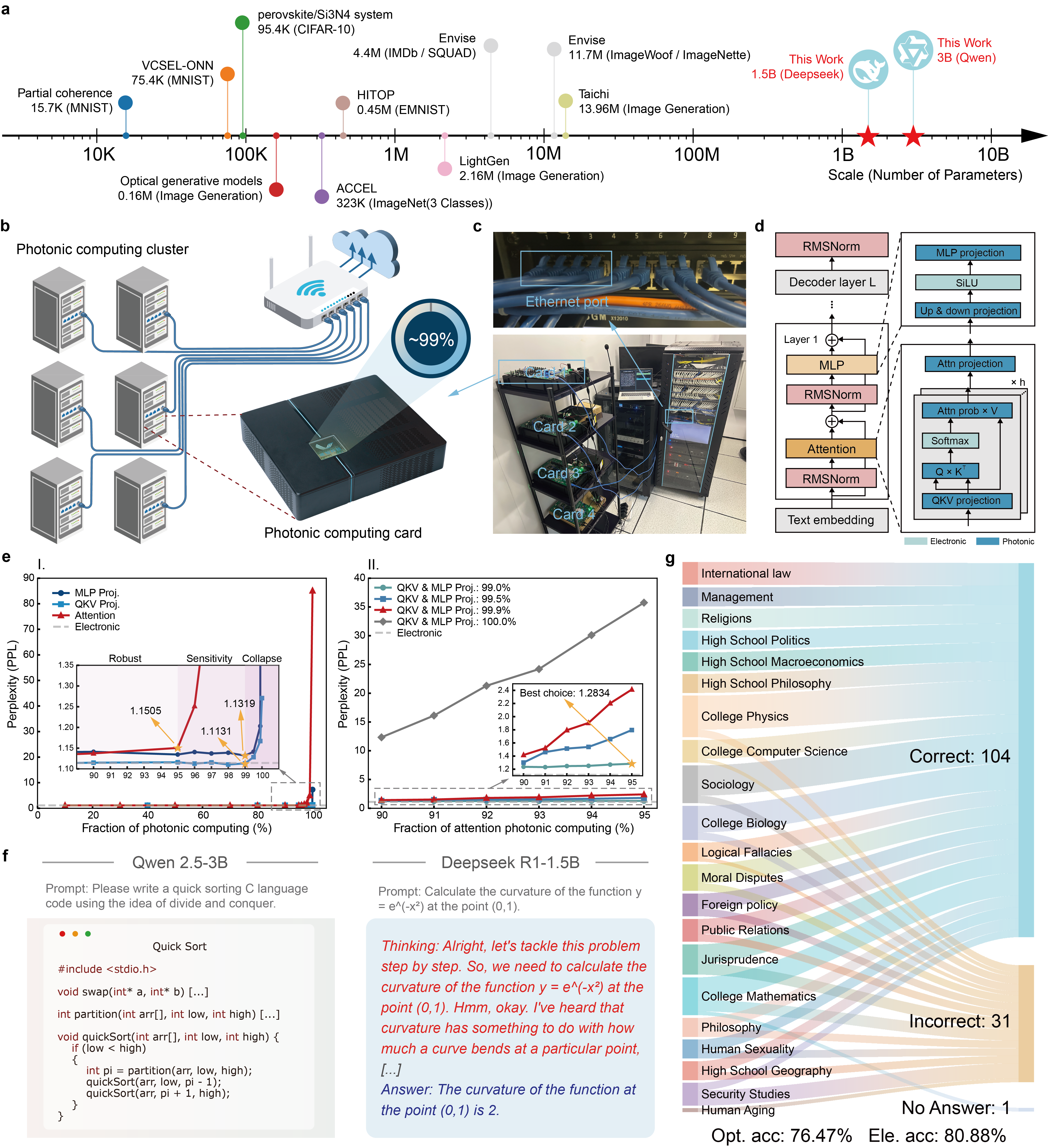}
\caption{\textbf{LLM inference based on the parallel computing cluster. a,} Comparison of task scales across photonic computing platforms. The photonic cluster, marked with starred points for DeepSeek 1.5B and Qwen 3B, achieves model sizes 2–3 orders of magnitude larger than current state-of-the-art photonic platforms. {\bf b,} Schematic of the photonic computing cluster. {\bf c,} Multi-card inference demonstration. The computation is distributed across four interconnected compute cards housed in a standard server rack, with workload data routed via a network switch to execute large-scale model inference. {\bf d,} Block diagram of Qwen transformer. Photonic (blue) and electronic (green) computing are shown in detail in the figure. {\bf e,} Inference stability across varying photonic computing ratios. I illustrates the sensitivity of individual LLM operators to the photonic computing ratio. II demonstrates the performance trade-off of the overall network across varying proportions of photonic computing. {\bf f,} Results of text generation for different tasks using Qwen2.5-3B and DeepSeek-R1-Distill-Qwen-1.5B. {\bf g,} Results for multiple choice question on partial MMLU dataset with Qwen2.5-3B. Proj., projection. Acc., accuracy.}
\label{fig3}
\end{figure*}

\vspace{3pt}
\noindent\textbf{LLM inference based on the parallel computing cluster} \\
\noindent Fig. \ref{fig3}a demonstrates that existing photonic computing platforms are currently restricted to running models with parameter scales at the million level. To break this barrier, we construct the first photonic parallel computing cluster capable of billion-parameter LLM inference. As illustrated by the physical data flow in Fig. \ref{fig3}b, the cluster operates on a networking topology, where interconnected photonic computing nodes are linked via standard network ports and Ethernet cables. Fig. \ref{fig3}c shows how data are transmitted through TCP protocols to a central router, which dynamically distributes massive LLM workloads across parallel nodes. Using this network infrastructure, we deploy DeepSeek 1.5B and Qwen 2.5-3B, scaling the execution of photonic AI by 2-3 orders of magnitude.

As shown in Fig. \ref{fig3}d, we offload  dominant matrix-vector multiplications (query-key-value (QKV), multi-layer perceptron (MLP), and Attention projections) to the distributed photonic cluster. In contrast, nonlinear operations (normalization, softmax) and sensitive activation outliers are assigned to electronic units. Our systematic performance trade-off analysis, presented in Fig. \ref{fig3}e, reveals a critical inflection point in model perplexity (PPL). The single operator sensitivity analysis (Fig. \ref{fig3}e, I) demonstrates that while the MLP and QKV projections remain highly stable up to a 99\% photonic computing fraction (maintaining low PPL of 1.1131 and 1.1319, respectively), the attention module exhibits earlier sensitivity, with its stability threshold capping at 95\% (PPL 1.1505). Using our quantization and distribution algorithm, the cluster can sustain this extremely high photonic computing ratio, providing massive acceleration without degrading the baseline PPL. A more detailed discussion of our evaluation criteria is provided in Methods.


While PCU handles the majority of the workload, the remaining ~1\% electronic computing is a critical component required to process activation outliers. The performance trade-off analysis between photonic computing ratio and generation quality (Fig. \ref{fig3}e, II) confirms that attempting 100\% photonic execution for QKV and MLP projections leads to severe PPL degradation, soaring past 35. However, by strictly maintaining a 99\% photonic ratio for QKV and MLP alongside a 95\% ratio for attention, we achieve an optimal operational point with a near-baseline PPL of 1.2834. All following evaluations are performed under this operating configuration. A more detailed discussion of photonic computing ratio is provided in Supplementary Note \uppercase\expandafter{\romannumeral2}. This quantization and distribution algorithm effectively resolves the fundamental trade-off between maximizing photonic hardware utilization and preserving generative quality. (Detailed distribution algorithm is provided in Methods and Extended Data Fig.~\ref{extended_fig2}).

Enabled by this algorithm, the cluster achieves near-electronic performance across representative tasks and established benchmarks. As shown in Fig. \ref{fig3}f, both deployed LLMs generate high-quality code and step-by-step mathematical reasoning, with performance close to that of the electronic baseline. Furthermore, evaluation on the rigorous multi-disciplinary Massive Multitask Language Understanding (MMLU) benchmark (Fig. \ref{fig3}g) demonstrates that our photonic cluster achieves 76.47\% accuracy. All output tokens are generated autoregressively by decoding on the photonic computing card. This performance is only marginally below the 80.88\% electronic baseline, delivering consistent execution across law, science, and humanities tasks.

\begin{figure*}[ht]
\centering
\includegraphics[width = 18cm]{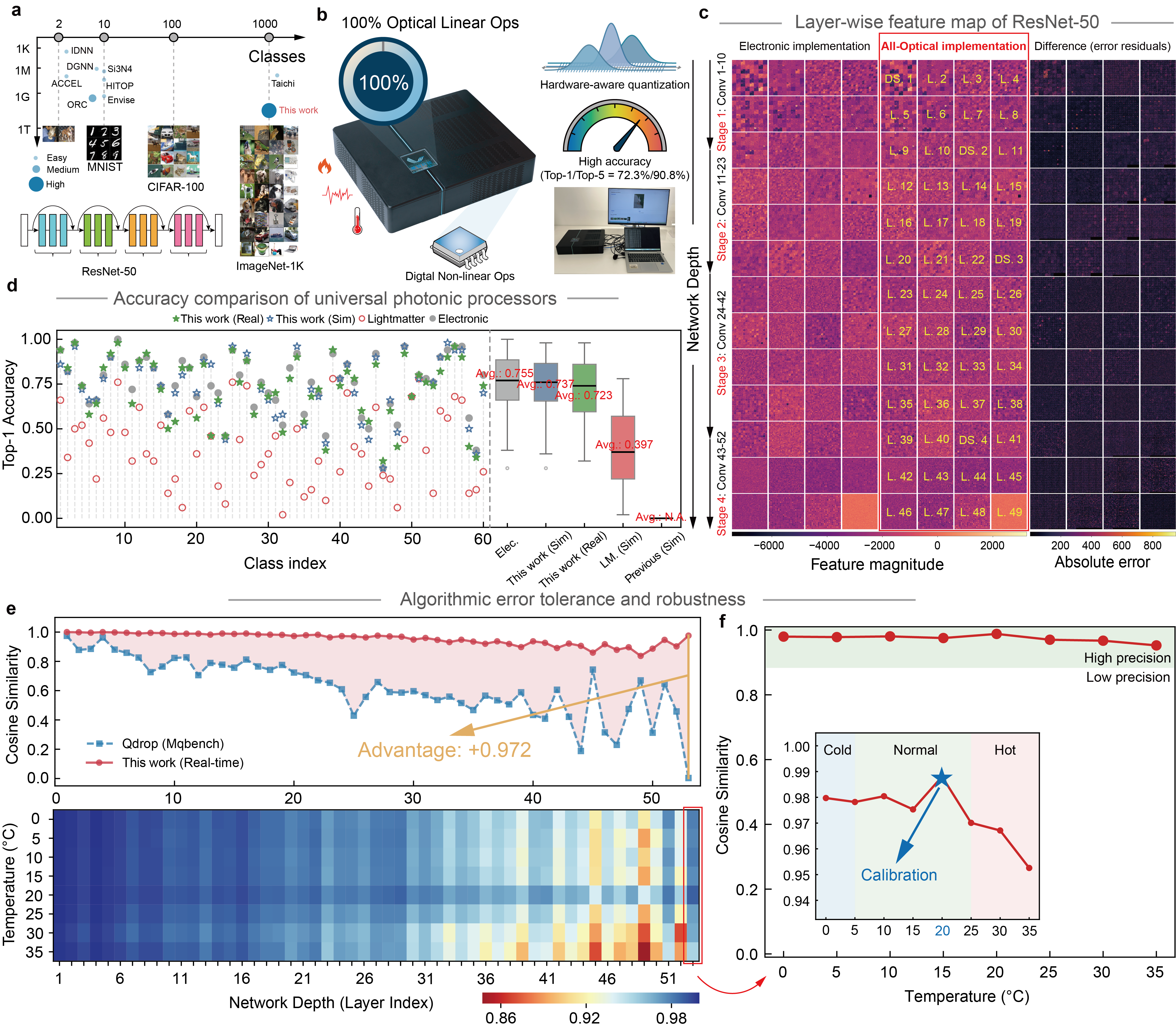}
\caption{\textbf{High-precision and robust CV inference. a,} Comparison of task difficulty across photonic computing platforms. \textbf{b,} Schematic of high accuracy and robustness in all-photonic computing. \textbf{c,} Layer-wise feature map of ResNet-50. From left to right, the maps display the electronic computation, the all-optical computation (highlighted in the red box), and the error residuals between the two. The yellow text indicates the corresponding layer numbers within the original network. \textbf{d,} Accuracy comparison of universal photonic processors. The left panel details the class-wise Top-1 accuracy, while the right panel displays the overall Top-1 accuracy distributions across the complete dataset. Evaluated platforms include the electronic baseline, this work (simulation), this work, Envise (Ref. \cite{ahmedUniversalPhotonicArtificial2025}), and the previous generation processor (simulation). \textbf{e,} Algorithmic error tolerance and robustness. The top graph compares the layer-wise cosine similarity (relative to the electronic baseline) between standard post-training quantization (PTQ) algorithm (blue) and the proposed photonic-aware quantization (red). The bottom heatmap visualizes the layer-wise cosine similarity of the photonic-aware quantization against electronic computations across varying temperatures. \textbf{f,} Output cosine similarity between the all-optical and electronic computations for the last linear layer across different temperatures (calibrated only once at 20 °C). Sim, simulation. Elec., electronic. LM., Ref. \cite{ahmedUniversalPhotonicArtificial2025}.
}
\label{fig4}
\end{figure*}

\vspace{3pt}
\noindent\textbf{High-precision and robust CV inference}\\
\noindent We use our photonic-aware quantization and distribution algorithm to achieve robust visual recognition, explicitly demonstrating the vast potential of all-optical computing in complex, large-scale inference tasks. As illustrated in Fig. \ref{fig4}a, previous photonic platforms remain restricted to simple datasets with significantly lower task complexity and fewer classes. By contrast, we demonstrate that GRAPE can support the deployment of the ResNet-50 network to process the full ImageNet-1K benchmark. All network linear layers excluding the input and output layers are executed on PCU, while nonlinearities remain in the electronic domain. This architecture yields a 72.3\% Top-1 and 90.8\% Top-5 accuracy, approaching the performance of standard electronic systems as detailed in Fig. \ref{fig4}b (Detailed photonic-aware algorithm is provided in Methods and Extended Data Fig.~\ref{extended_fig1}).

Feature map analysis in Fig. \ref{fig4}c shows that our algorithm enables high layer-by-layer feature fidelity on our compute card, which underlies the strong system-level accuracy. For clarity of presentation, we randomly sample 60 classes from the test set for inference, entirely maintaining the original network structure and 1000-class output space unmodified (see Methods). Across all ResNet-50 bottleneck layers, the photonic outputs perfectly match the electronic baseline, with negligible error even at the deepest layers. Our architecture substantially outpaces preceding general-purpose photonic processors, as benchmarked in Fig. \ref{fig4}d. It maintains consistent class-wise accuracy, avoiding the performance collapse typical of other photonic platforms when executing complex tasks.

Beyond output precision, our algorithm ensures environmental robustness, mitigating a fundamental limitation of standard post-training quantization (PTQ) methods. Fig. \ref{fig4}e demonstrates that, compared to the QDrop PTQ algorithm from MQBench (see Methods), our method maintains a significantly higher layer-wise cosine similarity (0.972) against the electronic baseline deep within the network. To evaluate thermal robustness, we place the card in a temperature-controlled chamber and perform a single initial calibration at 20°C. The ambient temperature is then varied from 0 to 35°C in 5°C increments, and the cosine similarity between the last-layer photonic output feature vector and its electronic counterpart is measured at each temperature, as shown in Fig. \ref{fig4}f. Thus, our algorithm effectively buffers the hardware against thermal drift, enabling large-scale visual inference with stable, recalibration-free precision. More demonstrations of CV workloads are provided in Supplementary Note \uppercase\expandafter{\romannumeral3}.

\begin{figure*}[ht]
\centering
\includegraphics[width = 18cm]{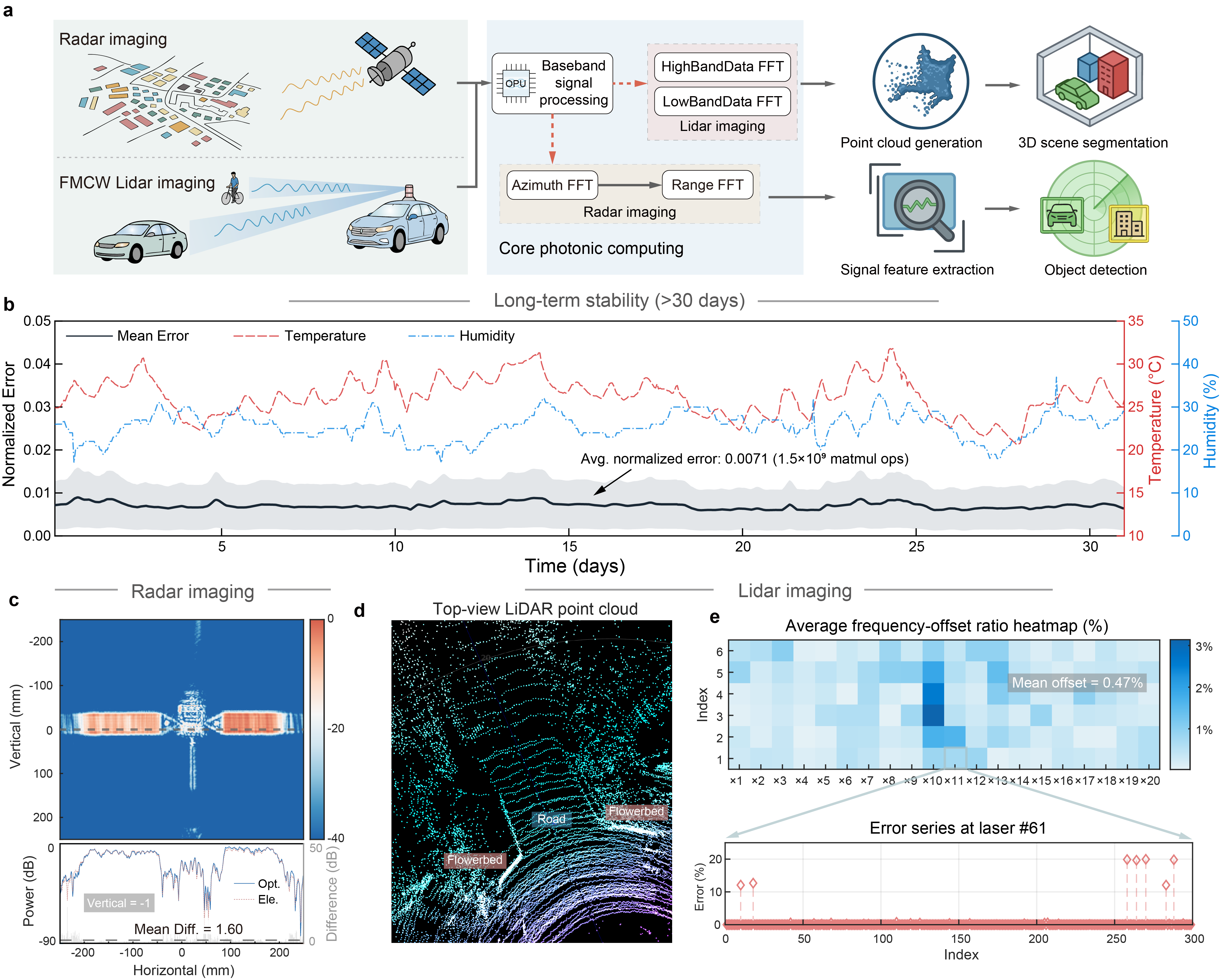}
\caption{\textbf{GRAPE for edge computing workloads.} \textbf{a,} Schematic of edge computing. FFT is the core computing part of the photonic computing platform (blue background), with 100\% of the operations performed on our platform. \textbf{b,} Results of continuous, uninterrupted matrix multiplication for >30 days. No calibration operations were performed during the operation. The blue line represents humidity, the red line represents temperature, and the gray line represents calculation accuracy. \textbf{c,} Three-dimensional imaging results of the millimeter-wave radar using GRAPE, including the resulting power distribution from the central slice in the vertical direction. \textbf{d,} Top-view LiDAR point-cloud imaging result obtained after FFT-based point cloud processing using GRAPE on the compute card. \textbf{e,} Heatmap depicting the average frequency offset (top), with each square representing an individual laser indexed sequentially from 1 to 120 (index increases from left to right and bottom to top). The quantitative results for the relative frequency offset obtained from FFT calculations of each point cloud corresponding to laser \#61 are shown below, where the horizontal axis represents the index of the 300 point clouds. Opt., optical. Ele., electronic. Diff., difference.}
\label{fig5}
\end{figure*}

\vspace{3pt}
\noindent\textbf{GRAPE in edge computing workloads}\\
\noindent To verify the capability of GRAPE on the Gazelle photonic compute card from centralized settings to a potential solution for edge computing, we must demonstrate not only cross-task compatibility but also qualify with long-term stability under real-world conditions. As illustrated in Fig. \ref{fig5}a, we validate this generality by targeting two computationally demanding edge signal processing scenarios: satellite radar imaging and frequency-modulated continuous-wave (FMCW) LiDAR imaging, where the core FFT computations are successfully offloaded to our compute card to enable high-speed processing.

Before deploying these specific workloads, we first subject the compute card to an environmental robustness test to verify its long-term stability, a critical requirement for edge deployment. We expose the card to natural, continuous fluctuations in ambient temperature and humidity for 30 days. Tasked with executing a massive workload of \(1.5 \times 10^9\) matrix operations under these uncontrolled conditions, the card exhibits remarkable robustness. As shown in Fig. \ref{fig5}b, it maintains an extremely low average normalized error of 0.0071, with absolutely no performance degradation over time. This shows that our card can deliver stable and highly reliable performance even when placed in uncontrolled physical environments.

We evaluate the system's practical viability using real-world data streams. We conduct radar imaging experiments using a satellite model, with raw echo data sourced from an open-access dataset (Ref. \cite{rs13173366}). Fig. \ref{fig5}c shows the imaging results obtained from FFT-processed echo data on the computing system. A line plot comparing the central vertical slice from both photonic and electronic computations reveals excellent agreement, with an average difference of only 1.6 dB.

To further verify the generality and precision limits of our proposed FFT scheme, we push the card to handle FMCW LiDAR imaging. Our experiments involve 120 lasers, each scanning 300 points. Fig. \ref{fig5}d presents the LiDAR point cloud imaging results. Target objects are clearly identifiable within the point cloud, highlighting features such as roads and flowerbeds. Fig. \ref{fig5}e provides a quantitative comparison between photonics-processed and electronics-processed LiDAR imaging results. To assess FFT accuracy, we calculate the mean frequency deviation per laser as:
\begin{equation}
\Delta f = \frac{\lvert f_{\mathrm{opt}} - f_{\mathrm{ele}} \rvert}{f_{\mathrm{ele}}},
\end{equation}
where $f_{\mathrm{opt}}$ and $f_{\mathrm{ele}}$ are the frequencies corresponding to the peak FFT amplitudes from photonic and electronic computations, respectively. The overall relative frequency deviation is less than $1\,\%$. We take laser \#61 as an example: 87.7\% of points yield exact peak frequency estimates, and 97.7\% fall within a relative error margin of  $1\,\%$, confirming the high accuracy of the photonic FFT strategy in LiDAR imaging. More results on edge computing workload execution are presented in Supplementary Note \uppercase\expandafter{\romannumeral4}.

\vspace{3pt}
\noindent
\textbf{Discussion and Conclusion} \\
Our architecture reinforces a key principle for scalable photonic computing: the goal is not to replace electronics, but to fuse photonic speed and energy efficiency with electronic precision and flexibility. By using this co-designed architecture, photonic hardware is verified to be naturally suited to accelerating compute-dense linear operations, while electronics remains essential for accurate, programmable, and versatile general-purpose processing in some cases. This division of labor matches the requirements of many modern AI workloads well, which often exhibit high arithmetic intensity and can tolerate reduced numerical precision\cite{dallyHardwareDeepLearning2023, yinH3PIMAPHeterogeneityAwareMultiObjective2025, mcmahonPhysicsOpticalComputing2023}.

While our implementation is currently based on Gazelle, the core principles of GRAPE—photonic-aware quantization and hybrid photonic–electronic workload distribution—may be extended to other classes of photonic hardware, including Mach--Zehnder modulator (MZM) meshes\cite{shenDeepLearningCoherent2017,paiExperimentallyRealizedSitu2023}, microring resonator arrays\cite{liuHighprecisionProgrammingLargescale2024}, and other reconfigurable architectures\cite{lin120GOPSPhotonic2024,ouHypermultiplexedIntegratedPhotonics2025}. More broadly, the system-level strategy developed here may also be informative for other analog computing paradigms, such as compute-in-memory (CIM) \cite{sunFullSpectrumComputinginmemory2023,huangMemristorbasedHardwareAccelerators2024,mehonicRoadmapNeuromorphicComputing2024,buchelAnalogFoundationModels2025}, which face similar challenges in calibration, variability, and workload deployment.

To assess the scaling potential of GRAPE, we examined the architecture across multiple levels of abstraction, including tile-level behavioral modeling, roofline-based performance analysis, and component-level energy-efficiency projection. It is shown that GRAPE could reach 2,118 TOPS in the single-wavelength configuration and 33,893 TOPS with the WDM-enabled configuration, with corresponding compute efficiencies of 1.80 TOPS/W and 10.6 TOPS/W, respectively. These values represent technology-informed implementation scenarios based on currently available high-speed silicon photonic devices. This projected architectural scaling is further reflected at the application level: for ResNet-50, the projected on-board throughput increases from about 19,000 images/s to more than 51,000 images/s at batch size \(B=1\), and the throughput advantage of the WDM-enabled configuration becomes even larger under batched execution, reaching about \(8.6\times\) at \(B=32\).

Looking forward, advances in material platforms, heterogeneous photonic integration, and joint opto-electronic co-design may further improve the throughput and energy efficiency achievable within GRAPE. On the device side, low-power electro-optic materials and modulators, including thin-film lithium niobate (TFLN) ~\cite{huIntegratedElectroopticsThinfilm2025,lin120GOPSPhotonic2024}, lead zirconate titanate (PZT)-based electro-optic devices~\cite{liPZTOpticalMemristors2025}, and non-volatile photonic devices based on phase-change materials~\cite{dongPartialCoherenceEnhances2024}, could reduce modulation and weight-holding overheads. Heterogeneous integration could further enable optical routing, modulation, and weight storage to exploit material platforms selected for their respective advantages.
At the same time, joint opto-electronic co-design of the encoding path could further improve the system performance: RC equalization and related electrical compensation techniques have been shown to reach encoding rates far beyond their intrinsic electro-optic bandwidth~\cite{chowdhury212Gb091pJDirectDrive2026}. As photonic parallelism continues to scale, further gains will increasingly depend on application-specific opto-electronic interfaces, including ADCs, DACs, TIAs, and auxiliary electronic datapaths designed around the precision, bandwidth, channel-count, and energy requirements of photonic computing rather than those of conventional communication or data-acquisition systems. Developing such computing-specific components will require coordinated advances across photonic devices, electronic circuits, system architectures, packaging, and manufacturing, and thus close interaction between the academic and industrial communities.

Altogether, we present GRAPE—a physically realized and experimentally validated general-purpose photonic computing architecture. It demonstrates strong generality, robustness, and flexibility, exhibiting excellent adaptability, and pointing out a realistic path to deploying photonic computing in diverse tasks and varying operating environments, much like a GPU. GRAPE illustrates a clear shift: photonic computing is beginning to move beyond niche demonstrations toward a practical and powerful computing paradigm—one with the potential to contribute meaningfully to the future landscape of AI and high-performance computing.

\vspace{6pt}
\noindent \textbf{Methods}\\
\begin{footnotesize}

\noindent\textbf{Detailed information on the hardware platform for evaluation.}
We implement the GRAPE framework on the Gazelle opto-electronic computing platform\cite{gazelle}. The core PCU is an integrated photonic chip fabricated in a standard silicon-on-insulator (SOI) process, incorporating electro-optic MZMs, high-speed PDs and related devices. In the current prototype, the chip integrates 24 MZMs in total, all with a measured 3-dB electro-optic bandwidth of 50--70 MHz. Among them, 8 MZMs serve as vector modulators for input encoding, whereas 16 MZMs, arranged as an \(8 \times 2\) array, serve as weight modulators, enabling native \(2 \times 8\) MVM. The electro-optic response of the MZMs was further characterized, as shown in Extended Data Fig.~\ref{mzm_test}. The PDs exhibit a bandwidth of 30--35 GHz. The chip is wire-bonded to a PCB interposer to interface with analog mixed-signal modules, including high-speed DACs and drivers for electrical signal generation, as well as TIAs and ADCs for photocurrent readout and digitization. A 1310 nm distributed-feedback (DFB) laser provides the optical input of the PCU, operating at an output power of approximately 20 mW. 
The total optical insertion loss along the signal path is estimated to be \(\sim 14.6\) dB, based on contributions from the grating couplers (\(\sim 1\) dB per coupler), 1-to-2 splitters (\(\sim 3.05\) dB per stage), MZMs (\(\sim 0.62\) dB per modulator at 0 V bias), and silicon waveguides (\(\sim 0.45\) dB/cm).

\vspace{3pt}
\noindent \textbf{Calibration and compensation methods.}
The Gazelle compute card employs a two-stage, hardware-in-the-loop calibration procedure to mitigate hardware non-idealities inherent to our electro-optic MZM-based incoherent architecture---such as finite extinction ratios, photodetector dark currents, and channel-dependent transmission variations.

First, each vector modulator (VM) is calibrated independently via a dedicated monitor port. The output optical power of the $m$-th channel is modeled as
\begin{equation}
P_m = x_m O_m + B_m,
\end{equation}
\noindent where $x_m \in \{0, 1\}$ is the encoded vector value, $O_m$ is the optical modulation amplitude (OMA), and $B_m$ is the optical intensity of the ``0'' state. Importantly, the ``0'' state is not assumed to be an ideal zero-power level, nor is the ``1'' state assumed to be uniform across channels. The compute card establishes a channel-specific numerical-to-DAC LUT based on the measured transfer response of each channel, which accurately maps target numerical values to drive codes.

Second, all weight modulators (WMs) within a single dot-product channel are calibrated sequentially using the end-to-end system dot-product outputs. Because the photocurrents from multiple matrix elements are summed at the TIA input node, these elements cannot be calibrated in isolation. Instead, a differential measurement scheme is employed to isolate the contribution of an individual WM. To calibrate the WM located at column $j$ and row $m$ ($w_{jm}$), all vector channels except the $m$-th channel are set to the ``0'' state. Next, two sequential output readings are acquired from the ADC: first, the vector element $x_m$ is set to ``1'' and the system output is recorded as $Y_1$; second, $x_m$ is set to ``0'' and the system output is recorded as $Y_2$. The difference $Y_1 - Y_2$ yields an isolated response proportional to
\begin{equation}
f_{jm}(i_1, i_2) \cdot O_m,
\end{equation}
\noindent where $f_{jm}$ is the transfer function of the WM driven by currents $(i_1, i_2)$, and $O_m$ is the known OMA of the corresponding vector channel. This differential approach effectively cancels out common-mode offsets introduced by the finite extinction ratios of the vector modulators ($B_i$) and the cumulative dark current of the photodetectors. By sweeping the drive currents $(i_1, i_2)$, a multi-bit LUT is constructed that maps the desired matrix weight $w_{jm}$ to the specific WM drive signals. This process is repeated sequentially for all matrix elements within the dot-product channel.

\vspace{3pt}
\noindent\textbf{Photonic-aware quantization \& hybrid workload distribution algorithm.}\\
\noindent\textbf{For retraining-feasible models.} In this implementation, we use LTSimulator\cite{LTSimulator}, a photonic hardware simulator meticulously constructed to mirror the exact physical characteristics and inherent noise profiles of the hardware platform. During the quantization-aware training phase, linear operators are reconstructed using simulated photonic matrix multiplications. By directly incorporating these hardware-realistic noise profiles into the low-precision fake quantization process, the network is forced to optimize within a simulated environment mathematically identical to the physical chip. Consequently, the trained low-bit model intrinsically develops a targeted noise robustness that aligns precisely with the actual noise floor of the physical photonic hardware, effectively immunizing the weights against expected physical imperfections prior to deployment.

Upon deployment, this resilient quantized model is further stabilized through a lightweight in-batch calibration process designed to mitigate any residual systematic hardware deviations. By comparing the initial photonic outputs against ideal electronic results over a small calibration set (typically three batches), we isolate the channel-wise bias. Averaging this discrepancy across batches allows for the extraction of precise compensation parameters. Ultimately, the synergistic combination of pre-emptive, hardware-matched noise training and active inference calibration guarantees high-fidelity execution of the full photonic inference pipeline.

\noindent\textbf{For retraining-infeasible models}. For a given weight matrix \(W \in \mathbb{R}^{m\times n}\), we perform column-wise symmetric 8-bit quantization. Specifically, for the \(j\)-th column, we first compute the maximum absolute value as \(a_j = \max_{i}|W_{ij}|\), then define the scale factor for each column as
\begin{equation}
s_j = \frac{a_j}{127}
\end{equation}
The quantized integer representation is then obtained by symmetric quantization:
\begin{equation}
\hat{W}_{ij} = \operatorname{clip}\left(\left\lfloor \frac{W_{ij}}{s_j}\right\rceil, -127, 127\right), \quad
\tilde{W}_{ij} = s_j \hat{W}_{ij},
\end{equation}
where \(\hat{W}_{ij}\in\mathbb{Z}\) is the stored integer within the interval \([-127,127]\), and \(\tilde{W}_{ij}\) is the reconstructed floating-point value. This column-wise independent scaling preserves the numerical dynamic range and enables efficient hardware implementation through column-wise multiplication.

For the activations \(A\), we introduce a photonic-aware quantization scheme. Outlier values are identified based on a threshold \(\tau\) (determined via empirical percentile or heuristics), and stored in full FP32 precision:
\begin{equation}
A_{\text{fp32}}=\{\,a\in A\mid |a|>\tau\,\},\quad A_q=A\setminus A_{\text{fp32}}
\end{equation}
The remaining activations, \(A_q\), are quantized in a piecewise manner by dividing them into two intervals according to their relative magnitudes:
\begin{equation}
\begin{aligned}
R_1 &:\,[0,\,0.5a_{\max}], \quad
R_2:\,(0.5a_{\max},\,a_{\max}], \\[4pt]
\end{aligned}
\end{equation}
where \(a_{\max} = \max A_q\). Each interval is extracted using binary masks \(M_k=\mathbf{1}_{A_q\in R_k}\), forming masked sub-matrices \(A_k=M_k\odot A_q\). Since \(A_k\ge 0\) , the quantization scale for each segment is defined using its upper bound \(u_k=\max A_k\):
\begin{equation}
\begin{aligned}
s_k &= \frac{u_k}{q_{\max,k}-q_{\min,k}}, \\
\text{with}\quad (q_{\min,k},q_{\max,k}) &=
  \begin{cases}
    (8,15), & k=1,\\[6pt]
    (0,255),   & k=2.
  \end{cases}
\end{aligned}
\end{equation}
The quantization and dequantization of each segment follow:
\begin{equation}
\hat{A}_k=\left\lfloor\frac{A_k}{s_k}\right\rceil+q_{\min,k},\quad\tilde{A}_k=(\hat{A}_k-q_{\min,k})\,s_k.
\end{equation}
The final reconstructed activation is the sum of the dequantized intervals and preserved FP32 outliers:
\begin{equation}
\tilde{A}=A_{\text{fp32}}+\sum_{k=1}^{2}\tilde{A}_k.
\end{equation}

\vspace{3pt}
\noindent\textbf{LLM workload implementation.} 
LLM inference is fully implemented using the \textsc{NumPy} framework. Specifically, the Qwen2.5-3B model comprises 36 decoder layers, while the DeepSeek-R1-Distill-Qwen-1.5B model, distilled from the original Qwen architecture, adopts the same structural framework but with 28 decoder layers. All model parameters required for inference are quantized from the officially provided training checkpoint\cite{qwen2.5}.

\vspace{3pt}
\noindent\textbf{Testing and evaluation criteria.} 
All results are measured on our compute cards, using a standard hallucination-disambiguation prompt (“Which is larger, 9.9 or 9.11”). Based on this prompt, we quantitatively evaluate and analyze the perplexity (PPL), using the FP32 answer as the reference label. In this setting, we empirically observe that PPL > 1.4 already corresponds to severe errors, and PPL > 2.0 often indicates near-gibberish outputs.

\vspace{3pt}
\noindent \textbf{QDrop for weight reconstruction.} 
QDrop is widely recognized as an effective method for solving extremely low-bit quantization problems\cite{wei2022qdrop}. In this framework, each full-precision activation $a$ is represented as a multiplicative perturbation $\hat{a}=a(1+u)$, where the quantization-induced noise $u$ is randomly sampled from a Bernoulli mixture distribution:
\begin{equation}
u(x)=
\begin{cases}
0, & \text{with probability } p,\\[4pt]
\dfrac{\hat{a}}{a}-1, & \text{with probability } 1-p,
\end{cases}
\quad p=0.5.
\end{equation}
This strategy ensures that each forward pass randomly switches between using full-precision and quantized activations, thus maximizing entropy and fully capturing the distribution of quantization-induced perturbations. Notably, the activation noise can be equivalently expressed as an input-dependent weight perturbation $v(x)$ based on the relation $W[a\odot(1+u)] = [W\odot(1+v)]a$, which enables a unified interpretation of quantization errors from both activations and weights.

Specifically, during block-wise reconstruction, QDrop optimizes the following objective:
\begin{flalign}
&\mathbb{E}_{x\sim\mathcal D_c}\Bigl[L(\hat{w},x,1+u(x))-L(w,x,1)\Bigr]\nonumber \\
&\quad\approx \mathbb{E}_{x\sim\mathcal D_c}\Bigl[L(\hat{w},x,1)-L(w,x,1)\Bigr] \nonumber \\
&\quad\quad+\,\mathbb{E}_{x\sim\mathcal D_c}\Bigl[L(\hat{w}\odot(1+v(x)),x,1)-L(\hat{w},x,1)\Bigr]
\end{flalign}
where the first term aligns with the traditional AdaRound objective of reconstructing weights, and the second term explicitly regularizes the Hessian, thereby promoting a flatter loss landscape. In practice, the algorithm injects Bernoulli-distributed noise in each forward pass, computes a mixed activation output $\tilde{a}_j$, and subsequently updates weights  by minimizing the reconstruction error $\|\tilde{a}_j - a_j\|_2^2$ via gradient descent. Iterating this process across all blocks significantly reduces dominant Hessian eigenvalues and the Hessian trace, thereby improving model robustness and accuracy under ultra-low-bit quantization.

\vspace{3pt}
\noindent \textbf{Computational scaling analysis.}
To assess the scaling potential of GRAPE, we employed two complementary performance models targeting distinct execution regimes. For networks in which each linear layer was executed on the PCU without PCU–EAU partitioning within the layer, such as ResNet-50, we used a behavioral tile-level model that resolves each layer into tiled executions determined by the physical photonic core dimensions. This model explicitly accounts for weight loading, photonic compute calls, partial-sum reassembly on the EAU, output-buffering stalls, host I/O, and per-layer control overhead, while nonlinear operations are executed on the EAU and modeled in a throughput-averaged manner. Using this framework, we evaluated three hardware configurations: the current \(2 \times 8 \times 1\) configuration, a projected \(128 \times 128 \times 1\) future single-wavelength system, and a \(128 \times 128 \times 16\) WDM-enabled system. The projected single-wavelength and WDM-enabled \(128\times128\) configurations yield board-only ResNet-50 inference latencies of 52.3~\(\mu\)s and 19.5~\(\mu\)s, corresponding to \(>19{,}000\) frames per second (FPS) and \(>51{,}000\) FPS, respectively; under batching, the WDM-enabled configuration maintains near-linear scaling up to \(B \approx N_{\mathrm{core}}\), reaching \(\sim246{,}000\) images/s at batch size 32. 

For hybrid linear computation jointly executed by the PCU and EAU, we developed a hybrid roofline model that generalizes the conventional single-processor roofline to heterogeneous photonic--electronic co-processing. In this formulation, a fraction \(\alpha\) of the total linear workload is assigned to the EAU and the remaining fraction \((1-\alpha)\) to the PCU, while the electronic-side and photonic-side operational intensities are related through a proportionality factor \(\kappa\). The resulting system-level throughput bound is
\begin{equation}
    P(I,\alpha)=\min\!\left(
\frac{A_e}{\alpha},
I \cdot BW_m,
\frac{A_o}{1-\alpha},
\frac{I \cdot BW_{eo}}{1-\alpha}\left(\kappa\alpha+1-\alpha\right)
\right),
\end{equation}

\noindent where \(A_e\) and \(A_o\) are the peak compute throughputs of the EAU and PCU, \(I\) is the overall operational intensity, \(BW_m\) is the memory bandwidth, and \(BW_{eo}\) is the electronic-to-photonic interface bandwidth. This model distinguishes workload partition from byte-traffic partition and captures the coupled effects of heterogeneous compute ceilings, shared-memory bandwidth, and cross-domain communication. Detailed derivations, hardware parameters, and external GPU comparisons are provided in Supplementary Notes.

\vspace{3pt}
\noindent \textbf{Energy efficiency scaling analysis.}
To evaluate the energy-efficiency scaling of GRAPE under the same single-wavelength and WDM-enabled \(128\times128\) design assumptions used in the computational analysis, we constructed a component-level power model for a \(128 \times 128\) photonic MVM tile operating at 64~GBaud. The model derives the minimum required optical power from a target computational precision, expressed as EBR and mapped to a receiver SNR requirement under the empirical weight distribution of the target workloads. The receiver sensitivity is then combined with the full optical link-loss budget to determine the required source power. Total system power further includes the dominant optoelectronic and electronic components, including vector and weight modulators, DACs, ADCs, photodetectors, TIAs, optical sources, auxiliary thermal management, and the electronic compute overhead associated with the EAU. 

Using this framework, we first evaluate a single-wavelength configuration and then extend the analysis to a 16-channel WDM-enabled architecture, in which wavelength-parallel execution increases the computational throughput while allowing the weight-modulator array to be shared across wavelength channels. Using experimentally reported component parameters from the literature, the projected compute efficiency reaches approximately 1.80~TOPS/W for the single-wavelength configuration and 10.6~TOPS/W for the 16-channel WDM configuration. The improvement arises primarily because the weight-modulator array is shared across wavelength channels, allowing throughput to scale proportionally with the number of wavelengths while the total power increases much more slowly. A broader parameter sweep over tile size and wavelength count further shows that coordinated spatial and wavelength parallelism can increase the projected efficiency beyond 20~TOPS/W. Detailed device assumptions, component-level power models, optical link and noise budgets, and full power breakdowns are provided in the Supplementary Notes.

\vspace{3pt}
\noindent\textbf{Data availability}\\
The data that support the plots within this paper and other findings of this study are available from the corresponding authors upon reasonable request. 

\vspace{3pt}
\noindent\textbf{Code availability}\\
The codes that support the findings of this study are available from the corresponding authors upon reasonable request.

\end{footnotesize}
\vspace{20pt}

\normalem
\bibliography{REF.bib}


\vspace{12pt}
\begin{footnotesize}

\vspace{6pt}
\noindent \textbf{Acknowledgment}

\noindent 
L.C. acknowledges the Beijing Municipal Natural Science Foundation (Grant No. Z220008), the National Key Research and Development Program of China (Grant No. 2021YFB2801200), the Beijing Municipal Science $\&$ Technology Commission, Administrative Commission of Zhongguancun Science Park (Grant No. Z231100006023007), the National Natural Science Foundation of China (Grant No. 12293052), Joint Research Project of the Shijiazhuang-Peking University Cooperation Program. We thank Chen Chen, Xin Gu and Xiaomin Feng from the Xizhi Technology company for their support in the experiments. We thank Zelun Pan and Zixuan Zhou from Peking University for inspiring discussions. We thank Tianbo Sun from the LightIC company for his assistance with the LiDAR data processing. The experiments are supported by High-performance Computing Platform of Peking University, Peking University Nano-Optoelectronic Fabrication Center and Peking Nanofab.

\vspace{6pt}
\noindent \textbf{Author contributions}

\noindent 
L.C., Z.Z. and Z.W. conceived the idea. Y.S. and H.M. provided support for the hardware platform. L.C., Z.Z., Z.W. and Z.H. designed the experiments.  Z.W., Z.Z. and Z.H. performed the experiments and processed the data, with the help of Y.S., H.M., Shiyue H., S.Y., Chun Y., Q.L., Xiangpeng Z., Yujun C., Jiahui H., Hao H., Yang H., J.Z. and Feng Wang. Z.W., Z.H. and Shiyue H. provided theoretical analysis. Z.W., Z.Z. and Z.H. wrote the manuscript, with contributions from all authors. L.C., Y.S. and H.M. supervised the project.

\vspace{6pt}
\noindent
\textbf{Additional information} 

\noindent Supplementary information is available in the online version of the paper. Reprints and permissions information is available online. Correspondence and requests for materials should be addressed to Huaiyu Meng, Yichen Shen or Lin Chang.

\vspace{6pt}
\noindent \textbf{Competing interests} 

\noindent The authors have related patents granted under patent numbers US 11,734,555 B2, US 11,907,832 B2, 202410097237.X, PCT/CN2025/072650 and TW114102109.
\end{footnotesize}

\makeatletter
\renewcommand{\fnum@figure}{\textbf{Extended Data Fig.} \thefigure}
\renewcommand{\fnum@table}{\textbf{Extended Data Table} \thetable}
\makeatother

\clearpage
\setcounter{figure}{0}
\renewcommand{\thefigure}{\textbf{\arabic{figure}}}
\setcounter{table}{0}
\renewcommand{\thetable}{\textbf{\arabic{table}}}


\begin{figure*}[h]
\centering
\includegraphics[width = 18cm]{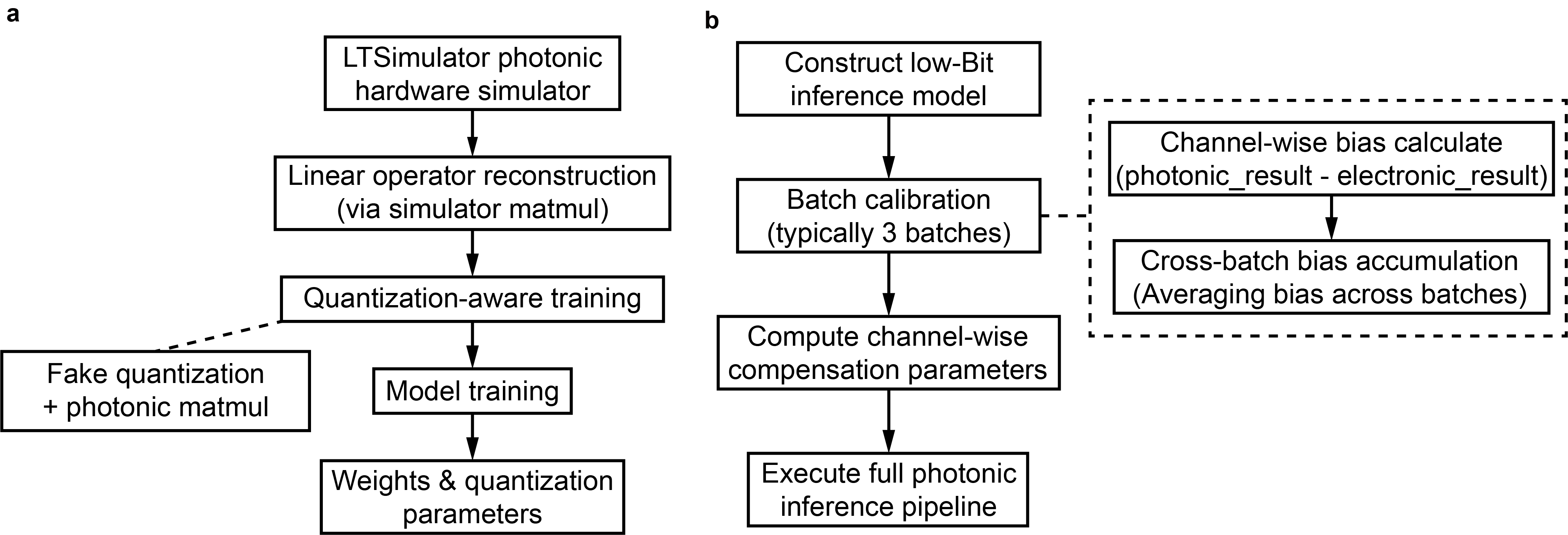}
\caption{\textbf{Photonic-aware quantization \& hybrid workload distribution algorithm for retraining-feasible models.} \textbf{a,} Flowchart of the hardware-aware quantization training pipeline. The process utilizes a photonic hardware simulator (LTSimulator) to reconstruct linear operators via simulated matrix multiplications (matmul). This enables a photonic-aware quantization scheme that directly integrates low-precision fake quantization and simulated photonic matmul into the model training loop, ultimately yielding hardware-optimized weights and quantization parameters. \textbf{b,} Workflow for the photonic computing inference pipeline. Following the construction of a low-bit inference model, a batch calibration process (typically utilizing three batches) is executed to mitigate systematic hardware deviations. This involves calculating the channel-wise bias—defined as the discrepancy between the photonic and ideal electronic outputs—and averaging this error across batches. The accumulated bias is subsequently used to compute channel-wise compensation parameters, ensuring high-fidelity execution of the full photonic inference pipeline.}
\label{extended_fig1}
\end{figure*}

\begin{figure*}[h]
\centering
\includegraphics[width = 18cm]{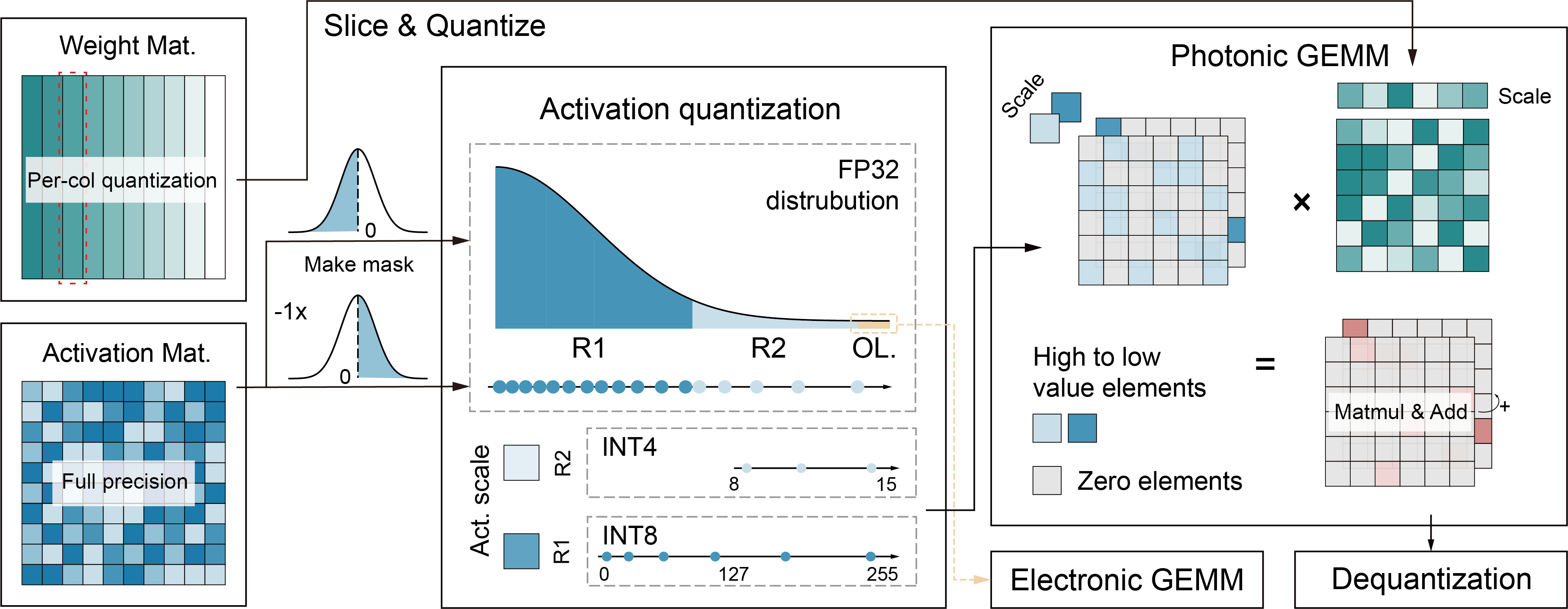}
\caption{\textbf{Photonic-aware quantization \& hybrid workload distribution algorithm for retraining-infeasible models.} \textbf{a,} Data flow chart of implementing end-to-end quantization and opto-electronic inference in LLM. The proposed algorithm integrates mixed-precision quantization and hybrid inference, combining photonic (blue) and electronic (yellow) processes, enabling high-accuracy outputs from LLMs.}
\label{extended_fig2}
\end{figure*}

\begin{figure*}[h]
\centering
\includegraphics[width = 12cm]{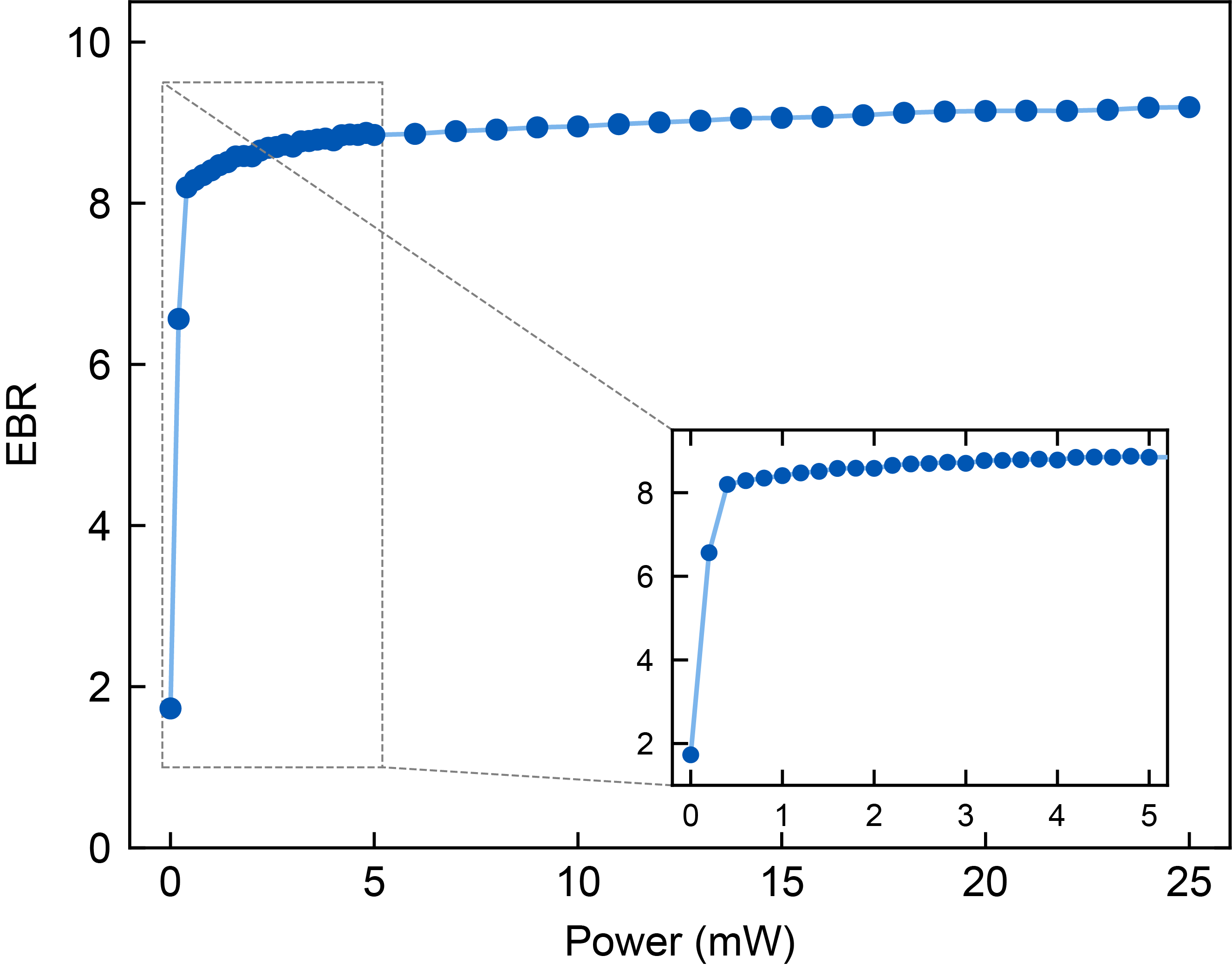}
\caption{\textbf{Dependence of PCU precision on incident optical power.} Output precision of 8-dimensional vector dot products, quantified in EBR units, as a function of incident optical power (0--30 mW). Dark blue circles denote experimental measurements. The inset enlarges the low-power regime (0--5 mW). Importantly, the system already achieves reliable calibrated operation at very low incident optical power, showing that our calibration algorithm does not rely on a high-power optical setting. Unless otherwise noted, the PCU is operated at 10 mW, and all experiments in this work were performed at this operating point.}
\label{extended_fig3}
\end{figure*}

\begin{figure*}[h]
\centering
\includegraphics[width = 12cm]{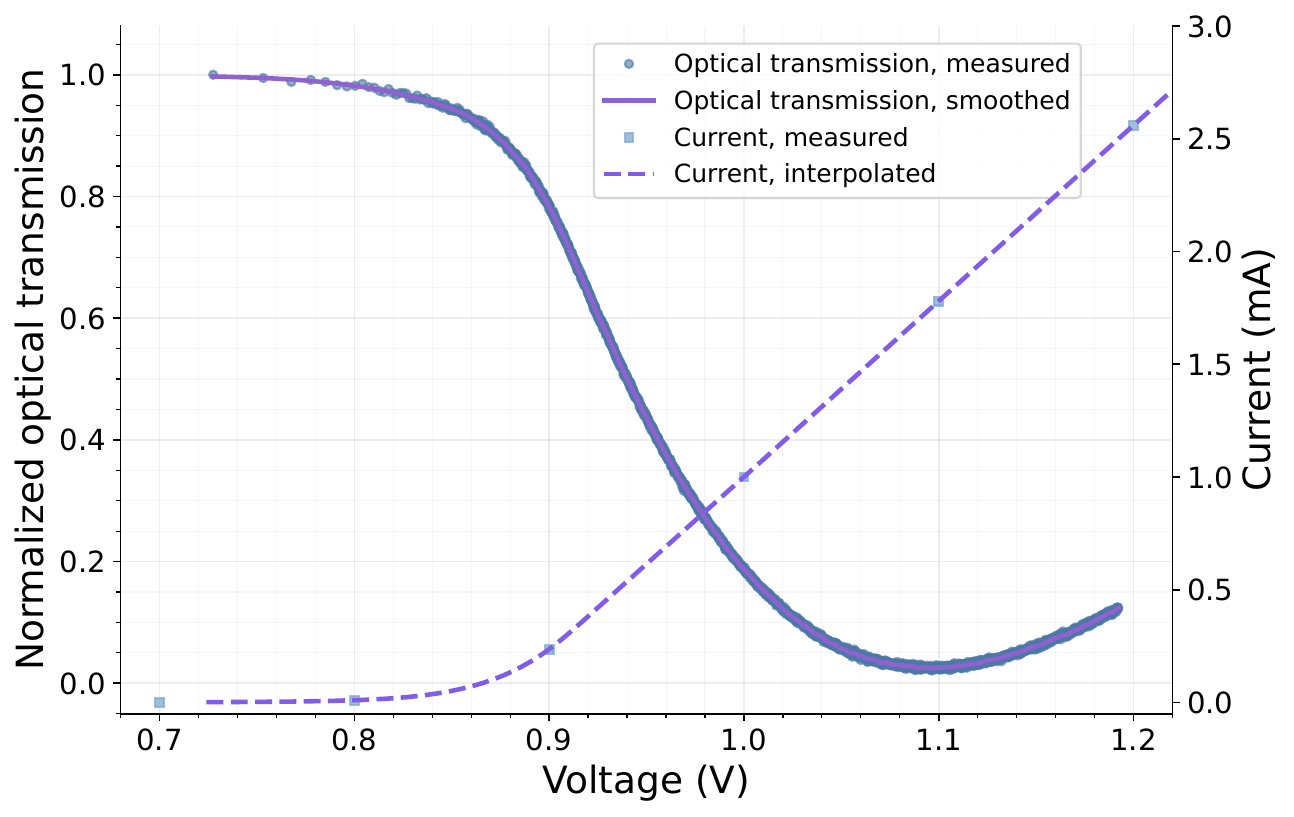}
\caption{\textbf{Electro-optic response of the modulator.} Normalized optical transmission as a function of applied voltage for the lower arm of the modulator, together with the corresponding current–voltage characteristic. Measured optical transmission data are shown as circles, and the solid line shows the smoothed response used for LUT-based mapping. Measured current values are shown as squares, and the dashed line shows the interpolated current curve obtained from the measured \(I-V\) data. The lower arm exhibits a pronounced transmission swing within a narrow driving-voltage range, while maintaining a low minimum transmission, indicating low \(V_{pp}\) operation together with a high extinction ratio.}
\label{mzm_test}
\end{figure*}

\begin{table*}[h]
\caption{\textbf{Comparison of experimentally processed problem scales in state-of-the-art photonic computing works.} N.A. indicates no available data.}
\label{tab:comparison_photonic}
\centering
\small
\setlength{\tabcolsep}{3pt}
\renewcommand{\arraystretch}{2}
\begin{ruledtabular}
\begin{tabular}{llllllll}
Work & Paradigm  & \makecell[l]{Fully \\reconfig.}& Model & Dataset & Input data size & \makecell[l]{Network \\ scale} & Tasks \\ \hline
Liao \textit{et al.}$^{\cite{liaoHeterointegratedPerovskiteSi3N42025}}$ & On chip & No & Customized MLP & CIFAR-10 & $(3,32,32)$ & 95.4K & Image classification \\ \hline
Xu \textit{et al.}$^{\cite{xuLargescalePhotonicChiplet2024}}$ & On chip  & No & Customized MLP & \makecell[l]{Omniglot \\ (1,623 classes)} & N.A. & N.A. & Image classification \\
 &  &  & Customized MLP & N.A. & $(3,64,64)$ & 13.96M$^{\dagger}$ & Image generation \\ \hline
Chen \textit{et al.}$^{\cite{chenAllanalogPhotoelectronicChip2023}}$ & \makecell[l]{Free space \\+ SRAM}  & No &  Customized CNN & \makecell[l]{ImageNet\\ (3 classes)} & $(1,256,256)$ & 323K & Image classification \\ \hline
Dong \textit{et al.}$^{\cite{dongPartialCoherenceEnhances2024}}$ & On chip & Yes & Customized CNN & MNIST & $(1,28,28)$ & 15.7K & Image classification \\ \hline
Chen \textit{et al.}$^{\cite{chenOpticalGenerativeModels2025}}$ & Free space & Yes & \makecell[l]{Digital encoder \\ + diffractive decoder} & \makecell[l]{MNIST \\ Fashion-MNIST} & (1,320,320) & 160K$^{\ddagger}$ & Image generation \\ \hline

Wang \textit{et al.}$ ^{\cite{wangDiffractiveTensorizedUnit2025}}$ & On chip & Yes$^{\S}$ & \makecell[l]{NLG} & \makecell[l]{The Little Prince}  & \makecell[l]{8 words}  & \makecell[l]{19.92M}  & \makecell[l]{Text continuation} \\ 
 & & & N.A. & \makecell[l]{MNIST \\ Fashion-MNIST} & $(1,32,32)$ & N.A. & Image classification \\
\hline
Ahmed \textit{et al.}$^{\cite{ahmedUniversalPhotonicArtificial2025}}$ & On chip & Yes & TinyBert & IMDB, SQuAD & N.A. & 4.4M & \makecell[l]{Text classification, \\span extraction} \\ 
 &  &  & ResNet18 & \makecell[l]{ImageWoof, \\ImageNette} & $(3,224,224)$ & 11.7M & Image classification \\ \hline
\rule{0pt}{4ex}
\textbf{This work} & \textbf{On chip} & \textbf{Yes} & \textbf{ResNet50} & \textbf{\makecell[l]{ImageNet-1K \\ (1,000 classes)}} & \bm{$(3,224,224)$} & \textbf{25.6M} & \textbf{Image classification} \\
 &  &  & \textbf{DeepSeek R1 1.5B} & \textbf{N.A.} & \textbf{2048 tokens} & \textbf{1.5B} & \textbf{Logical reasoning} \\
 &  & & \textbf{Qwen 2.5 3B} & \textbf{MMLU} & \textbf{2048 tokens} & \textbf{3B} & \textbf{Text generation} \\

\end{tabular}
\end{ruledtabular}

\vspace{1mm}
\begin{flushleft}
\footnotesize $^{\dagger}$ Predominantly realized via fixed diffractive components.\\
\footnotesize $^{\ddagger}$ Parameter count based only on components physically implemented in the optical system.\\
\footnotesize $^{\S}$ Reconfigurable via dynamic modulation across recurrent flows, while diffractive weights remain fixed after fabrication.

\end{flushleft}
\end{table*}

\begin{table*}[t]                 
  \centering
  \caption{\bf Test accuracy of GRAPE for different tasks compared with 32-bit floating-point GPU.}
  \label{grape}
  \begin{ruledtabular}
    \begin{tabular}{@{}llccccc@{}}    
      Model & Task & Metrics & GPU (FP32) (\%) & Quantization & GRAPE (\%) & GRAPE of GPU (\%)\\
      \midrule
      U\textendash Net & COVID-19 & Dice & 88.3 & W4A4 & 86.03 & 97.43\\
      \midrule
      \multirow{2}{*}{ResNet50} & ImageNette & Top-1 & 90.47 & W8A8 & 87.97 & 97.24\\
      \cmidrule(lr){2-7}                       
                               & ImageWoof  & Top-1 & 80.94 & W6A6 & 76.56 & 94.59\\
      \midrule
      Qwen2.5-3B & MMLU & Accuracy (option)\tnote{\dag} & 80.88 & W8A8 & 76.47 & 94.55\\
      \midrule
      FFT & N.A. & N.A. & N.A. & INT8 & N.A. & 99.53\\
    \end{tabular}
     \begin{tablenotes}
        \footnotesize
        \item[\dag] Accuracy indicates the proportion of correct option predictions made by the model during inference.
      \end{tablenotes}
      \end{ruledtabular}
\end{table*}

\end{document}